\documentclass[conference]{IEEEtran}
\IEEEoverridecommandlockouts
\usepackage{amsmath,amssymb,bm}
\usepackage{booktabs}
\usepackage{url}
\usepackage{xcolor}
\usepackage{tikz}
\usepackage{graphicx}
\usetikzlibrary{arrows.meta,positioning,fit}

\begin{document}

\title{RISE-DAC: RSSI-Informed Diffusion Actor–Critic for Persistent Multi-UAV Data Collection}

\author{\IEEEauthorblockN{
Liyuan Zhang, A K M Salman Hosain, Jiang (Linda) Xie, and Ran Zhang} \\ %
\IEEEauthorblockA{Department of Electrical and Computer Engineering, 
University of North Carolina at Charlotte, USA}

\IEEEauthorblockA{Email: \{$lzhang51,ahosain,jxie1,rzhang8$\}@charlotte.edu} %
\thanks{This work has been submitted to the IEEE for possible publication. Copyright may be transferred without notice, after which this version may no longer be accessible.}
}
\maketitle
\begin{abstract}

Unmanned aerial vehicle (UAV)-enabled data collection provides a flexible solution for retrieving data from geographically distributed remote sensors. However, persistent multi-UAV trajectory planning becomes challenging with imperfect spatial information of sensors and stochastically evolving data demands. To address this challenge, 
we propose RISE-DAC, a received signal strength indicator (RSSI)-informed diffusion actor--critic framework, for coordinated continuous UAV control. 
The objective is to minimize the expected time-averaged maximum sensor backlog.
Specifically, UAV-collected RSSI measurements are used to construct probabilistic sensor-location belief maps, from which credible regions are derived to establish conservative data collection conditions for simulation-based policy training. 
A conditional diffusion actor is trained with twin critics to learn coordinated continuous UAV movements through denoising regularization and action-value guidance. 
Simulation results across eight different sensor distributions demonstrate that RISE-DAC achieves more stable learning and reduces average maximum sensor backlog by $49.5\%$ compared with the soft actor--critic benchmark. 
It also exhibits substantially smaller performance degradation under sensor-location uncertainty.
\end{abstract}

\section{Introduction}

UAV-assisted data collection has attracted considerable attention for environmental monitoring in remote and infrastructure-limited areas, where terrestrial connectivity is unavailable or insufficient.
Many such applications, including wildfire monitoring and local weather observation, require timely access to updated sensor measurements, making repeated UAV visits necessary.
Data collection performance therefore depends strongly on coordinated UAV trajectory planning 
to ensure efficient and timely data collection.

Existing studies have investigated joint UAV trajectory and service planning using optimization and heuristic methods.
For example, \cite{kudathanthirige2024optimum} jointly optimizes hovering locations and visiting order for energy-efficient data harvesting, while \cite{wan2024hybrid} develops a hybrid heuristic for multi-UAV collection with time-dependent data volumes and service times. 
However, the presence of environmental uncertainties 
and the long-horizon sequential nature of the problem, require adaptive decision-making that responds to evolving observations while considering the long-term temporal coupling of muli-UAV decisions. 

Deep Reinforcement Learning (DRL) offers a promising approach to this problem by learning policies through interactions with the operating environment, enabling observation-based decision-making while considering the long-term consequences\cite{zhang2026airship}. 
Once trained, these policies can generate adaptive control decisions with low online computational overhead, thus avoiding the need to repeatedly solve complex optimization problems during execution. 
As a result, DRL has been extensively applied to continuous UAV maneuver control, sensor scheduling, and attention-based trajectory generation \cite{li2022continuous,zhu2024attention}.

Despite of the decision-making method, initially unknown sensor locations pose a fundamental challenge to UAV trajectory planning. In practice, exact sensor coordinates may be unavailable due to limited positioning capabilities, incomplete deployment records, or changes in sensor locations after deployment. To infer user spatial information, radio measurements have been exploited to estimate device locations and channel characteristics\cite{chen2023model}, as well as user-density distributions \cite{zhao2026fokker}. Motivated by these approaches, we leverage UAV-collected received signal strength indicator (RSSI) measurements to construct probabilistic sensor-location estimates. Nevertheless, the resulting spatial uncertainty may still lead to inaccurate data collection feedback in the simulated environment and potentially mislead policy training.

In addition to spatial uncertainty, the problem also requires coordinated trajectory control under stochastic packet arrivals. With these uncertainty factors, different trajectory decisions may lead to multiple effective coordination patterns for the same observation. A conventional single-Gaussian policy, such as soft actor–critic (SAC)\cite{Mondal2025SAC} and Proximal Policy Optimization (PPO)\cite{Mrad2022PPO}, may have difficulty representing these alternative joint actions. Recently, diffusion model has been increasingly applied to wireless network management \cite{DM2026}. Through iterative conditional denoising, diffusion-based policies can provide a more flexible representation of joint action distributions. This motivates us to develop a diffusion-based DRL framework for complex multi-UAV coordination under environmental uncertainties. 
Although pioneering works have explored diffusion-based control for persistent multi-UAV data collection, e.g., \cite{yu2025multi}, to the best of our knowledge, we are the first to jointly address initially unknown sensor locations and stochastic packet arrivals for long-term sensor-backlog-oriented trajectory optimization.



To this end, we propose RISE-DAC, an RSSI-informed diffusion actor--critic framework that coordinates continuous UAV movements to minimize time-averaged maximum sensor backlog.
Main contributions are summarized as follows:
\begin{itemize}
    \item \textbf{RSSI-informed environment construction}: We construct sensor-location belief maps from UAV-surveyed RSSI measurements and use the resulting credible regions to define conservative collection conditions for policy training, capturing the spatial uncertainty.

    \item \textbf{Diffusion-based trajectory control}: We develop a conditional diffusion actor--critic that learns joint continuous UAV movements through denoising regularization and action-value guidance to minimize time-averaged maximum sensor backlog. The training is simulation-based upon obtaining sensor-location estimates.

    \item \textbf{Performance Evaluation}: Extensive simulations demonstrate that compared to SAC, RISE-DAC achieves considerably lower average maximum sensor backlog, more stable convergence, and stronger resistance to packet-arrival and sensor-location uncertainties.
\end{itemize}

The remainder of the paper is organized as follows.
Sec.~\ref{sec:system_model} describes system model and problem formulation.
Sec.~\ref{sec:algorithm} details design of RSSI-informed diffusion actor--critic.
Sec.~\ref{sec:simu} presents simulation results.  
Sec.~\ref{sec:conclusion} concludes the paper.

\section{System Model and Problem Formulation}\label{sec:system_model}

\begin{figure}[!ht]
    \centering
    \includegraphics[width=0.8\columnwidth]{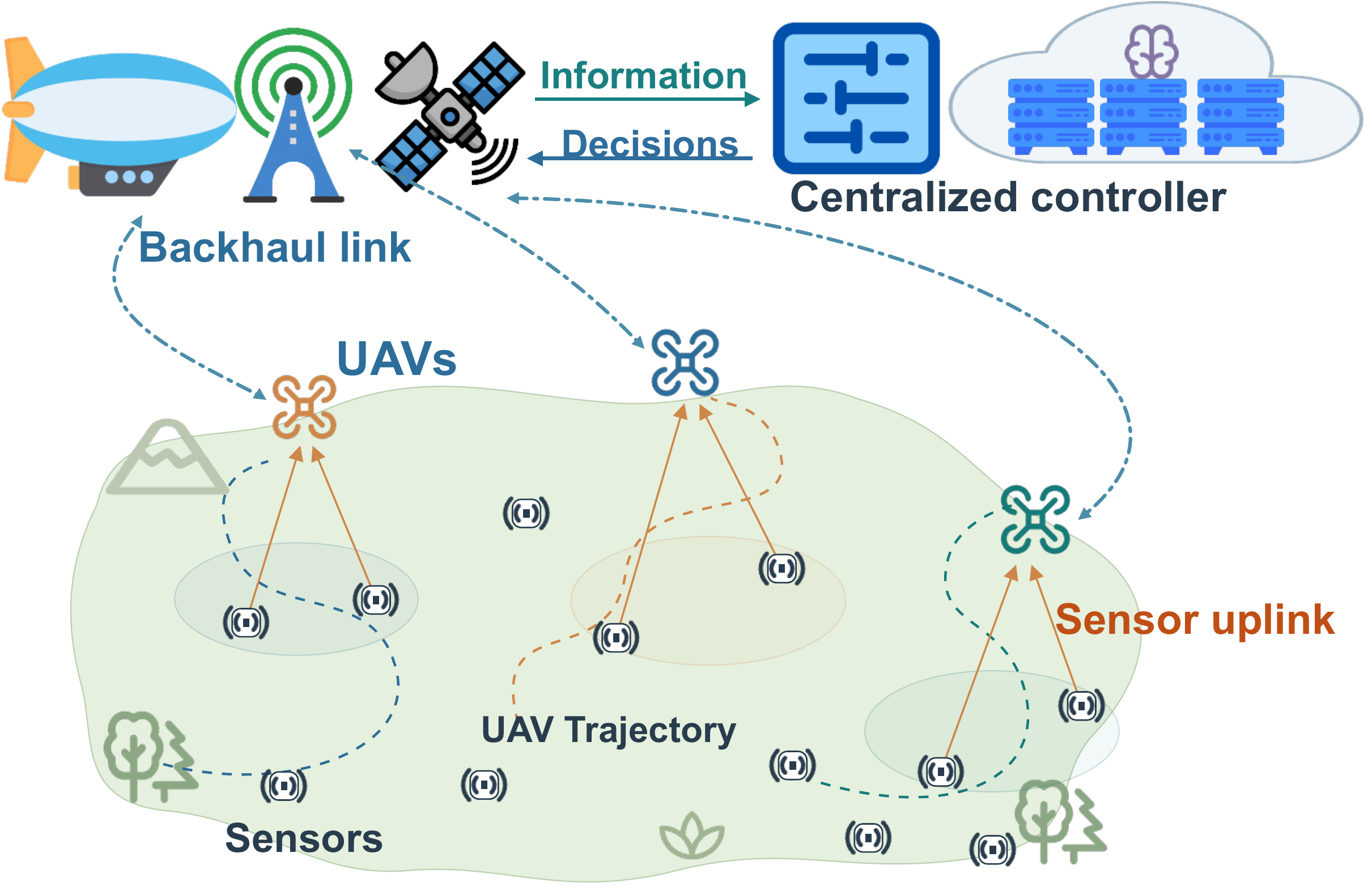}
    \vspace{-4pt}
    \caption{Multi-UAV data collection with a centralized controller. Bidirectional backhaul connectivity is provided through satellite links, terrestrial networks, or wireless links to nearby airborne platforms or ground stations where the centralized controller resides. The centralized controller conducts DRL training based on sensor-location estimates from UAV surveys. The nearby stations also serve as UAV recharging facilities to increase mission endurance.}
    \label{fig:system_model}
\end{figure}

Fig.~\ref{fig:system_model} illustrates the considered multi-UAV data-collection system.
We consider a set of stationary ground sensors indexed by $n\in
\mathcal{N}=\{1,\ldots,N\}$, deployed within a bounded
mission area $\mathcal{A}$ 
to monitor environmental conditions.
Sensor $n$ is located at $\mathbf{s}_n\in\mathcal{A}$ and intermittently generates data packets according to a certain stochastic process.
The sensor locations are initially unavailable to the UAVs.
A group of UAVs, indexed by $u\in\mathcal{U}=\{1,\ldots,U\}$, is deployed to collect data over $\mathcal{A}$ at a fixed altitude $H$. Denote the horizontal position of UAV $u$ at time $t$ as $\textbf{u}_u(t)$. The mission comprises two stages: \textit{a)} RSSI-based sensor localization, during which UAVs survey the region and collect RSSI measurements to estimate sensor locations, and \textit{b)} data collection, during which UAVs repeatedly collect the packets buffered at the sensors. 

\subsection{RSSI Measurements and Probabilistic Sensor Localization}
\label{subsec:rssi_model}

During the survey stage, each UAV broadcasts a discovery request at prescribed measurement positions.
Sensors receiving the request respond with short discovery response packets carrying identifiers that remain consistent throughout the mission.
The measurements at each position form a survey record
\begin{equation}
r_m=\left(\mathbf{q}_m,\{(n,z_{n,m}):n\in\mathcal{I}_m\}\right),
\end{equation}
where $\mathbf{q}_m\in\mathcal{A}$ is the UAV position, $\mathcal{I}_m$ is the set of sensors whose responses are received, and $z_{n,m}$ is the RSSI measured from sensor $n$.
The records collected by all UAVs at their measurement positions collectively form $\mathcal{R}=\{r_m\}_{m=1}^{M}$.




We adopt a log-distance path-loss model to describe the RSSI measurements, under which the RSSI from sensor $n$,
expressed in dBm, is modeled as
\begingroup
\setlength{\abovedisplayskip}{4pt}
\setlength{\belowdisplayskip}{4pt}
\setlength{\abovedisplayshortskip}{2pt}
\setlength{\belowdisplayshortskip}{2pt}
\begin{equation}
z_{n,m}=\mu_m(\mathbf{s}_n)+\varepsilon_{n,m},
\label{eq:rssi_observation}
\end{equation}
\endgroup
where $\mu_m(\mathbf{\mathbf{s}_n})$ is the nominal received power for a sensor at candidate position $\mathbf{s}_n\in\mathcal{A}$, given by
\begin{equation}
\mu_m(\mathbf{s}_n)
=P_0-10\alpha\log_{10}\!\bigl(d_m(\mathbf{s}_n)/d_0\bigr).
\label{eq:nominal_rssi}
\end{equation}
Here, $d_m(\mathbf{s}_n)$=$\sqrt{\|\mathbf{s}_n-\mathbf{q}_m\|^2+H^2}$ is the three-dimensional distance between the sensor position and the receiving UAV, $P_0$ is the reference received power at distance $d_0$, and $\alpha$ is the path-loss exponent.
The perturbations $\varepsilon_{n,m}\sim\mathcal{N}(0,\sigma^2)$ represent RSSI fluctuations in the decibel domain (i.e., slow fading) and are independent across sensors and survey records. 

For survey reception, a discovery response is assumed successfully received if and only if $\mu_m(\mathbf{s}_n)\ge P_{\mathrm{sen}}$, where $P_{\mathrm{sen}}$ is the receiver sensitivity threshold.
Request delivery and response are assumed reliable for sensors satisfying this condition.
Let $\Omega_m=\{\mathbf{x}\in\mathcal{A}:\mu_m(\mathbf{x})\ge P_{\mathrm{sen}}\}$ denote the reception region under the assumed threshold model.

A single RSSI measurement provides distance information but cannot uniquely determine the sensor location.
For a sensor $n\in\mathcal{I}_m$, the received response yields the spatial likelihood
\begin{equation}
\ell_{n,m}(\mathbf{x})
=
\begin{cases}
\phi_\sigma\!\left(z_{n,m}-\mu_m(\mathbf{x})\right),
& \mathbf{x}\in\Omega_m,\\
0,
& \mathbf{x}\in\mathcal{A}\setminus\Omega_m,
\end{cases}
\label{eq:received_likelihood}
\end{equation}
where $\phi_\sigma(\cdot)$ is the probability density of $\mathcal{N}(0,\sigma^2)$.
For $n\in\mathcal{N}\setminus\mathcal{I}_m$, we set $\ell_{n,m}(\mathbf{x})=0$ within $\Omega_m$ to exclude incompatible positions, and $\ell_{n,m}(\mathbf{x})=1$ outside $\Omega_m$ to preserve their relative weights.
For a candidate region, testing its center alone is insufficient.
We conservatively exclude it only if it lies entirely outside $\Omega_m$ for a received response, or entirely inside $\Omega_m$ for a missing response (see Subsec.~\ref{subsec:belief_map}).


Combining the likelihoods across all survey records gives the location posterior of sensor $n$:
\begin{equation}
\begin{array}{@{}l@{}}
p_n(\mathbf{x}\mid\mathcal{R})
=\frac{1}{Z_n}p_{n,0}(\mathbf{x})
\prod\nolimits_{m=1}^{M}\ell_{n,m}(\mathbf{x}),
\quad \mathbf{x}\in\mathcal{A}.
\end{array}
\label{eq:location_posterior}
\end{equation}
where $p_{n,0}(\mathbf{x})=1/|\mathcal{A}|$ is the uniform location prior and $Z_n$ normalizes the posterior over $\mathcal{A}$.

\subsection{Data Collection Model}
\label{subsec:collection_model}

The data-collection stage is divided into $T$ time slots, indexed by $t=0,\ldots,T-1$, each of duration $T_{\mathrm{s}}$.
Each slot consists of a movement period $T_{\mathrm{move}}$ during which UAVs move to a new position according to the movement decisions and a collection period $T_{\mathrm{task}}=T_{\mathrm{s}}-T_{\mathrm{move}}$ during which the UAVs hover to collect data.

Ground sensors upload buffered packets to their serving UAVs using time-division multiple access (TDMA).
Sensors served by the same UAV transmit over the full bandwidth in different time intervals.
A UAV serves only sensors within a horizontal distance $R$ of its hovering position.
If a sensor lies within the service regions of multiple UAVs, the UAV with the best channel gain is selected.

Consistent with the nominal propagation model in Subsec.~\ref{subsec:rssi_model}, the channel gain from sensor $n$ to UAV $u$ is $G_{n,u}(\tau)=G_0\bigl(d_{n,u}(\tau)/d_0\bigr)^{-\alpha}$, where $G_0$ is the reference channel power gain at distance $d_0$ and $d_{n,u}(\tau)$ is the three-dimensional sensor--UAV distance at time $\tau$.
For sensor transmission power $P_t$, the corresponding reference received power is $P_tG_0$, consistent with $P_0$ in the RSSI model. 
The instantaneous uplink rate from sensor $n$ to its serving UAV $u$ is
\begin{equation}
r_{n,u}(\tau)
=
W\log_2\left(1+\mathrm{SINR}_{n,u}(\tau)\right),
\label{eq.rate}
\end{equation}
where $W$ is the available bandwidth.
The received signal-to-interference-plus-noise ratio is 
\begin{equation}
\mathrm{SINR}_{n,u}(\tau)=
\frac{P_tG_{n,u}(\tau)}
{n_0+\sum\nolimits_{k\in\mathcal{S}_u(\tau)\setminus\{n\}}
P_tG_{k,u}(\tau)}.
\label{eq.sinr}
\end{equation}
where $n_0$ is the receiver noise power and $\mathcal{S}_u(\tau)$ is the set of sensors transmitting on the same band at time $\tau$ whose signals are received at UAV $u$.
Under the intra-UAV TDMA schedule, interference arises from simultaneous transmissions associated with other UAVs.

Let $Q_n(t)$ denote the number of packets buffered at sensor $n$ at the beginning of slot $t$. During slot $t$,  sensor $n$ generates $A_n(t)$ new packets, and $S_n(t)$ packets are successfully collected by the serving UAVs.
Each packet contains $L_{\mathrm{pkt}}$ bits.
With $r_{n,u}(\tau)$, $S_n(t)$ is calculated as
\begin{equation}\label{eq.packets}
\begin{array}{l}
S_n(t)=\min \left\{\left\lfloor {\int_{\mathcal{T}_n(t)}r_{n,u}(\tau)d\tau}/L_\text{pkt}\right\rfloor,Q_n(t) + A_n(t) \right\},
\end{array}
\end{equation}
where $\mathcal{T}_n(t)$ is the set of transmission intervals allocated to sensor $n$ within slot $t$.
Note that our designed framework is applicable to general data collection models, yet the resulting strategies are model-dependent. 
For an unserved sensor, $\mathcal{T}_n(t)=\varnothing$ and $S_n(t)=0$.
The sensor queues evolve as
\begin{equation}
Q_n(t+1)=Q_n(t)+A_n(t)-S_n(t),\qquad n\in\mathcal{N}.
\label{eq:queue_dynamics}
\end{equation}
We define $B(t)=\max_{n\in\mathcal{N}}Q_n(t+1)$ as the maximum remaining sensor backlog at the end of slot $t$.

\subsection{Problem Formulation}
\label{subsec:problem}

Our objective is to coordinate UAV movements to minimize the long-term average maximum sensor backlog during the data-collection stage.
Let $\boldsymbol{\Delta}_u(t)$ denote the horizontal displacement of UAV $u$ in slot $t$.
A control policy $\pi$ determines joint displacement based on available observations, and ${\Pi}$ denotes the set of admissible policies.
The policy is designed using the sensor-location posteriors inferred from the survey, rather than the unavailable true sensor coordinates.
The problem is formulated as
\begin{align}
\min_{\boldsymbol{\Delta}_u(t),~u\in\mathcal{U}}\quad
&\mathbb{E}\!\left[\frac{1}{T}\sum_{t=0}^{T-1}B(t)\right]
\tag{P}\label{eq:problem}\\
\text{s.t.}\quad
&\text{Sensor queue dynamics: Eqs. }\eqref{eq.packets}\eqref{eq:queue_dynamics},
\tag{P-a}\label{eq:problem_queue}\\
&\mathbf{u}_u(t)\in\mathcal{A},
\quad \forall u,t,
\tag{P-b}\label{eq:problem_region}\\
&\boldsymbol{\Delta}_u(t)\in[-d_{\max},d_{\max}]^2,
\quad \forall u,t.
\tag{P-c}\label{eq:problem_displacement}
\end{align}
The expectation is taken over stochastic packet arrivals and policy randomness. 
Constraint~\eqref{eq:problem_queue} defines the evolution of sensor backlog under the data-collection model.
Constraint~\eqref{eq:problem_region} confines UAV positions $\textbf{u}_u(t)$ to the operating region $\mathcal{A}$.
Constraint~\eqref{eq:problem_displacement} bounds the displacement along each horizontal coordinate by $d_{\max}$.

\begin{figure*}[t]
    \centering
    \includegraphics[width=0.8\textwidth]{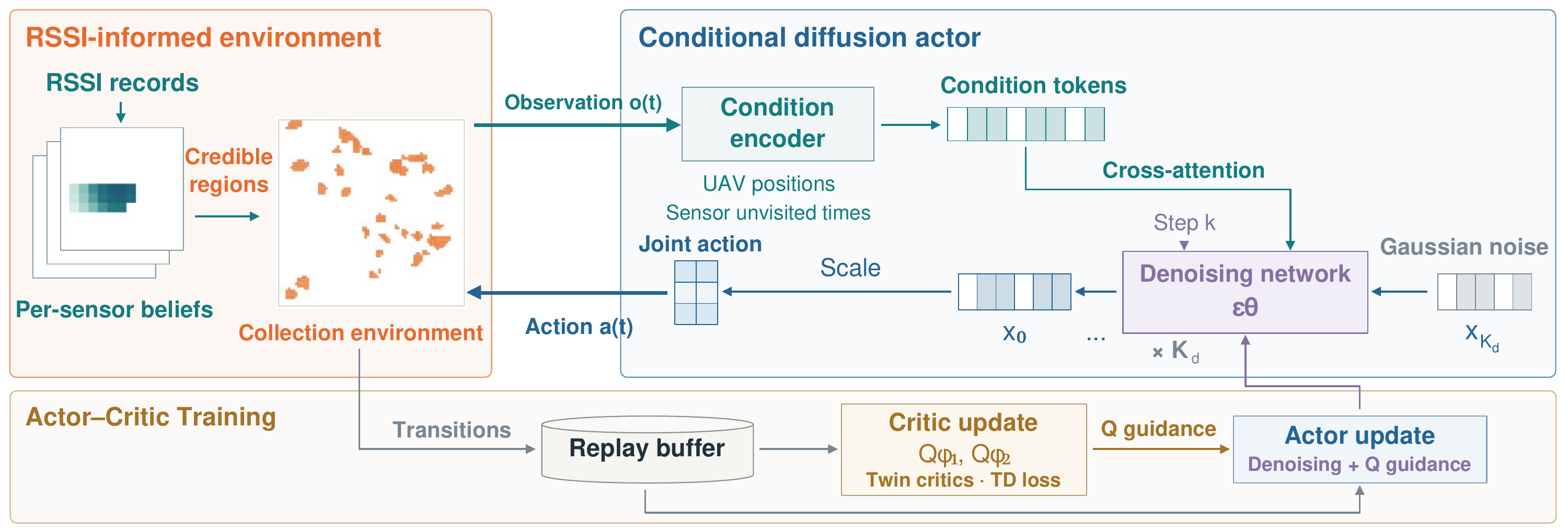}
    \vspace{-8pt}
    \caption{RSSI-informed conditional diffusion actor--critic framework for multi-UAV data collection.}
    \vspace{-6pt}
    \label{fig:framework}
\end{figure*}

\section{RSSI-Informed Diffusion Actor--Critic}
\label{sec:algorithm}
To address problem~\eqref{eq:problem}, we construct RSSI-based sensor belief maps for policy training and develop a conditional diffusion actor--critic for coordinated UAV trajectory control.
Fig.~\ref{fig:framework} illustrates the framework.

\subsection{RSSI-Based Sensor Belief Map Construction}
\label{subsec:belief_map}

UAVs collect the survey records $\mathcal{R}$ along prescribed
routes (see Section~\ref{sec:simu}).
We partition $\mathcal{A}$ into $J$ equal-area square cells
$\{C_j\}_{j=1}^{J}$, with centers $\mathbf{c}_j$ and side
length $\Delta$.
Using midpoint quadrature for the RSSI likelihood factors,
we compute the cell weights as
\begin{equation}
\widetilde{p}_{n,j}
=
\Delta^2 p_{n,0}(\mathbf{c}_j)
\prod_{m:\,n\in\mathcal{I}_m}
\phi_\sigma\!\left(z_{n,m}-\mu_m(\mathbf{c}_j)\right).
\label{eq:grid_weights}
\end{equation}
Following the region-exclusion rule in
Subsec.~\ref{subsec:rssi_model}, we set
$\widetilde{p}_{n,j}=0$ if any record satisfies
\begin{equation}
\begin{cases}
\|\mathbf{c}_j-\mathbf{q}_m\|-h_{\mathrm{cell}}>R_{\mathrm{det}},
& n\in\mathcal{I}_m,\\
\|\mathbf{c}_j-\mathbf{q}_m\|+h_{\mathrm{cell}}<R_{\mathrm{det}},
& n\notin\mathcal{I}_m,
\end{cases}
\label{eq:cell_exclusion}
\end{equation}
where $h_{\mathrm{cell}}=\Delta/\sqrt{2}$ is the cell's
half-diagonal and $R_{\mathrm{det}}$ is the horizontal
reception radius implied by the nominal received-power
threshold.
The normalized belief map is
\begin{equation}
p_{n,j}
=
\frac{\widetilde{p}_{n,j}}
{\sum_{k=1}^{J}\widetilde{p}_{n,k}}.
\label{eq:grid_belief}
\end{equation}

For each sensor, we retain cells in descending order of
$p_{n,j}$ until their cumulative probability reaches
$\beta\in(0,1)$.
The retained indices $\mathcal{J}_n^\beta$ define the credible
region $\mathcal{C}_n^\beta=
\bigcup\nolimits_{j\in\mathcal{J}_n^\beta}C_j$,
with $\sum\nolimits_{j\in\mathcal{J}_n^\beta}p_{n,j}\ge\beta$.
For visualization, $D_j=\sum_{n\in\mathcal{N}}p_{n,j}$
gives the expected sensor count per cell.

During training, a UAV must cover the sensor's entire
credible region, enforced through the sufficient condition
\begin{equation}
\max_{j\in\mathcal{J}_n^\beta}
\|\mathbf{c}_j-\mathbf{u}_u(t+1)\|
+h_{\mathrm{cell}}
\le R.
\label{eq:credible_region_coverage}
\end{equation}

\subsection{MDP Formulation}\label{subsec:mdp}

We model the underlying collection dynamics as a Markov decision process (MDP).
Since sensor backlogs are not continuously observable, the controller acts on partial observations.

\subsubsection{\textbf{Observation}}
At slot $t$, observation $\mathbf{o}(t)$ is defined as 
\begin{equation}\label{eq:rl_observation}
\mathbf{o}(t)=
\big[\mathbf{u}_1^{\mathsf T}(t),\ldots,
\mathbf{u}_U^{\mathsf T}(t),
\ell_1(t),\ldots,\ell_N(t)\big]^{\mathsf T}.
\end{equation}
where $\ell_n(t)$ is the elapsed time since sensor $n$ was last visited for collection.
For stationary sensors, location beliefs and credible regions remain fixed during policy learning.

\subsubsection{\textbf{Action}}
The joint action  is
\begin{equation}\label{eq:rl_action}
\mathbf{a}(t)=\big[\boldsymbol{\Delta}_1^{\mathsf T}(t),\ldots,\boldsymbol{\Delta}_U^{\mathsf T}(t)\big]^{\mathsf T}.
\end{equation}


\subsubsection{\textbf{Reward}}
Let $\mathcal{T}_K(t)$ contain the $K$ sensors with the largest pre-collection backlogs $Q_n(t)+A_n(t)$, and let $\mathcal{C}(t)$ denote the set of sensors covered for collection by at least one UAV.
The backlog-weighted top-$K$ service fraction is
\begin{equation}\label{eq:topk_service_fraction}
h_K(t)=
\frac{
\sum_{n\in\mathcal{T}_K(t)}
[Q_n(t)+A_n(t)]\,\mathbf{1}\{n\in\mathcal{C}(t)\}
}{
\sum_{n\in\mathcal{T}_K(t)}[Q_n(t)+A_n(t)]
},
\end{equation}
with $h_K(t)=0$ when denominator is zero. Define reward as
\begin{equation}\label{eq:rl_reward}
r(t)=r_0-B(t)\bigl[1-\rho h_K(t)\bigr]+p_{\mathrm{bd}}(t),
\end{equation}
where $r_0$ is a constant offset, $\rho\in[0,1]$ controls the service incentive, and $p_{\mathrm{bd}}(t)\le0$ penalizes attempted boundary violations.
The backlog term penalizes the maximum remaining sensor backlog, while the service incentive provides immediate feedback for collecting from high-backlog sensors even when the system maximum remains unchanged.
Each sensor is counted only once, regardless of overlapping UAV coverage.

\subsection{Conditional Diffusion Policy}
\label{subsec:conditional_diffusion_policy}
Under the above MDP formulation, we use an actor--critic framework to learn a conditional policy.
Diffusion policies can represent complex, multimodal action distributions beyond a single Gaussian parameterization \cite{wang2023diffusion}.
We therefore adopt a conditional diffusion actor and use twin critics to provide action-value estimates for policy improvement.

\subsubsection{Diffusion-Based Action Generation}
The diffusion model consists of a forward noising process and a learned reverse denoising process \cite{ho2020denoising}.
Let $\mathbf{x}_0=\mathbf{a}/d_{\max}\in[-1,1]^{2U}$ denote a normalized joint action, with diffusion steps indexed by $k=1,\ldots,K_{\mathrm d}$.
The forward process progressively corrupts the action with Gaussian noise, and its noisy representation at step $k$ can be sampled directly as
\begin{equation}
\mathbf{x}_k=\sqrt{\bar\alpha_k}\mathbf{x}_0+\sqrt{1-\bar\alpha_k}\boldsymbol\epsilon,
\quad \boldsymbol\epsilon\sim\mathcal{N}(\mathbf{0},\mathbf{I}_{2U}),
\label{eq:policy_forward_noise}
\end{equation}
where $\alpha_k=1-\beta_k$, $\bar\alpha_k=\prod_{i=1}^{k}\alpha_i$, and $\{\beta_k\}_{k=1}^{K_{\mathrm d}}$ is a prescribed variance schedule, with $\bar\alpha_0=1$.
When $\bar\alpha_{K_{\mathrm d}}$ is sufficiently small, the terminal noisy action is approximately distributed as $\mathcal{N}(\mathbf{0},\mathbf{I}_{2U})$.

The reverse process starts from $\mathbf{x}_{K_{\mathrm d}}\sim\mathcal{N}(\mathbf{0},\mathbf{I}_{2U})$ and generates an action through successive denoising steps conditioned on the observation $\mathbf{o}$.
At each step, an estimate of the original noise-free action is obtained as
\begin{equation}
\widehat{\mathbf{x}}_{0,k}=\operatorname{clip}_{[-1,1]}\!\left(\frac{\mathbf{x}_k-\sqrt{1-\bar\alpha_k}\boldsymbol\epsilon_\theta(\mathbf{x}_k,k,\mathbf{o})}{\sqrt{\bar\alpha_k}}\right),
\label{eq:policy_clean_estimate}
\end{equation}
where $\boldsymbol\epsilon_\theta(\mathbf{x}_k,k,\mathbf{o})$ is a shared denoising network that predicts the noise in \eqref{eq:policy_forward_noise} from the noisy action, diffusion step, and observation.
The reverse sample is then obtained as
\begin{equation}
\begin{aligned}
\mathbf{x}_{k-1}={}&\frac{\sqrt{\bar\alpha_{k-1}}\beta_k}{1-\bar\alpha_k}\widehat{\mathbf{x}}_{0,k}
+\frac{\sqrt{\alpha_k}(1-\bar\alpha_{k-1})}{1-\bar\alpha_k}\mathbf{x}_k\\
&+\sqrt{\widetilde\beta_k}\boldsymbol\xi_k,
\qquad k=K_{\mathrm d},\ldots,1,
\end{aligned}
\label{eq:policy_reverse_sample}
\end{equation}
where $\widetilde\beta_k=\beta_k(1-\bar\alpha_{k-1})/(1-\bar\alpha_k)$ and the $\boldsymbol\xi_k$ are independent standard Gaussian samples.
At the final step, $\widetilde\beta_1=0$.
This conditional reverse chain defines the normalized action distribution $p_\theta(\mathbf{x}_0\mid\mathbf{o})$.
At slot $t$, its final sample is mapped to $\mathbf{a}(t)=d_{\max}\mathbf{x}_0$ and executed in the environment.
The next action is generated from the updated observation
$\mathbf{o}(t+1)$.

\subsubsection{Denoising Network Structure}
To combine heterogeneous observation features, we project sensor unvisited times, UAV positions, and global age summaries into a common embedding space and concatenate them as condition tokens.
Identity and type embeddings distinguish individual entities and feature sources.
The noisy action $\mathbf{x}_k$ is embedded with the diffusion step $k$.
The condition tokens are then selectively fused into this representation through cross-attention, computed for each head as $\operatorname{Attn}=\operatorname{softmax}(\mathbf{Q}\mathbf{K}^{\mathsf T}/\sqrt{d_{\mathrm h}})\mathbf{V}$, where $\mathbf{Q}$ is projected from the action representation, $\mathbf{K}$ and $\mathbf{V}$ from the condition tokens, and $d_{\mathrm h}$ is the head dimension.
Feed-forward layers with GELU activation and a linear output head produce the $2U$-dimensional noise estimate $\boldsymbol\epsilon_\theta(\mathbf{x}_k,k,\mathbf{o})$.

\subsection{Actor--Critic Learning}
\label{subsec:diffusion_actor_critic_learning}
Simulation-based online training is performed through interaction with the RSSI-informed simulator, with transitions $(\mathbf{o},\mathbf{x}_0,r,\mathbf{o}',d_{\mathrm{term}})$ stored in a replay buffer $\mathcal{D}$ and sampled uniformly for learning.
The twin critics minimize
\begin{equation}
\mathcal{L}_{\mathrm{critic}}=\mathbb{E}_{\mathcal{D},\mathbf{x}'_0}\!\left[{\textstyle\sum\nolimits_{i=1}^{2}}H_\delta\!\left(Q_{\phi_i}(\mathbf{o},\mathbf{x}_0)-y\right)\right],
\label{eq:diffusion_critic_loss}
\end{equation}
where $y=\eta_r r+\gamma(1-d_{\mathrm{term}})\min_{i=1,2}Q_{\bar\phi_i}(\mathbf{o}',\mathbf{x}'_0)$ is the TD target, $H_\delta$ is the Huber loss with threshold $\delta$, $\eta_r$ scales the reward, and $\bar\phi_i$ denotes target-critic parameters.
Primes denote next-slot quantities, $d_{\mathrm{term}}$ indicates episode termination, and $\mathbf{x}'_0\sim p_\theta(\cdot\mid\mathbf{o}')$ is generated by the full reverse process.
The target is held fixed during critic optimization.

Combining diffusion-policy regularization\cite{wang2023diffusion} with action approximation\cite{kang2023efficient}, the actor minimizes the surrogate objective
\begin{equation}
\mathcal{L}_{\mathrm{actor}}=\lambda_{\mathrm{den}}\mathcal{L}_{\mathrm{den}}-\lambda_Q\mathbb{E}_{\mathcal{D},k,\boldsymbol\epsilon}\!\left[\min\nolimits_{i=1,2}Q_{\phi_i}(\mathbf{o},\widehat{\mathbf{x}}_{0,k})\right],
\label{eq:diffusion_actor_objective}
\end{equation}
where $\mathcal{L}_{\mathrm{den}}=\mathbb{E}_{\mathcal{D},k,\boldsymbol\epsilon}[\|\boldsymbol\epsilon-\boldsymbol\epsilon_\theta(\mathbf{x}_k,k,\mathbf{o})\|_2^2]/(2U)$ is the denoising loss, and $\lambda_{\mathrm{den}}$ and $\lambda_Q$ are fixed nonnegative weights.
During actor training, $k\sim\mathcal{U}(\{1,\ldots,K_{\mathrm d}\})$, and each action reconstruction requires a single denoiser evaluation.
Critic parameters remain fixed during actor updates, which are followed by soft target-critic updates.

\section{Numerical Results}
\label{sec:simu}

\subsection{Simulation Settings}

\begin{table}[!t]
\centering
\caption{Main Simulation Parameters}
\label{tab:sim_params}
\begin{tabular}{l c}
\toprule
Parameter & Value \\
\midrule  
Region size and UAV altitude ($|\mathcal{A}|$, $H$) & $400\times400$~m$^2$, $100$~m\\ 
Number of sensors and UAVs $(N,U)$ & $(50,3)$ \\
Slot durations $(T_{\mathrm{s}},T_{\mathrm{move}},T_{\mathrm{task}})$ & $(60,10,50)$~s \\
Maximum displacement $d_{\max}$ & $50$~m \\
Cell parameters $(J,\Delta)$ & $6400$, $5$~m \\
RSSI parameters $(P_0,\alpha,\sigma)$ & $(-30~\mathrm{dBm},2,2~\mathrm{dB})$ \\
Reference distance $d_0$ & $1$~m \\
Replay capacity and minibatch size & $10^5$, $128$ \\
Discount and weights $(\gamma,\lambda_{\mathrm{den}},\lambda_Q)$ & $(0.99,1,0.1)$ \\
Diffusion steps $K_{\mathrm d}$ & $4$ \\
Noise schedule $\{\beta_k\}_{k=1}^{K_{\mathrm d}}$ & Cosine \\
\bottomrule
\end{tabular}
\end{table}

We evaluate the proposed framework across eight randomly generated sensor distributions, with the main simulation parameters summarized in Table~\ref{tab:sim_params}.
Each sensor generates packets according to a Poisson arrival process with a rate of $0.05$ packets/s. 
Given this low traffic load, we assume that the backlog of a sensor is cleared whenever the collection condition is satisfied, thereby reducing the complexity.

\subsection{RSSI-Informed Sensor Localization}

UAVs follow prescribed strip-sweep routes with alternating sweep directions, using four passes with a nominal sweep-line spacing of $50$~m.
The credible-region threshold is set to $\beta=0.95$, meaning that each retained region contains at least $95\%$ of the corresponding sensor's posterior probability mass.

\begin{figure}[!t]
\centering

\includegraphics[width=0.7\columnwidth]{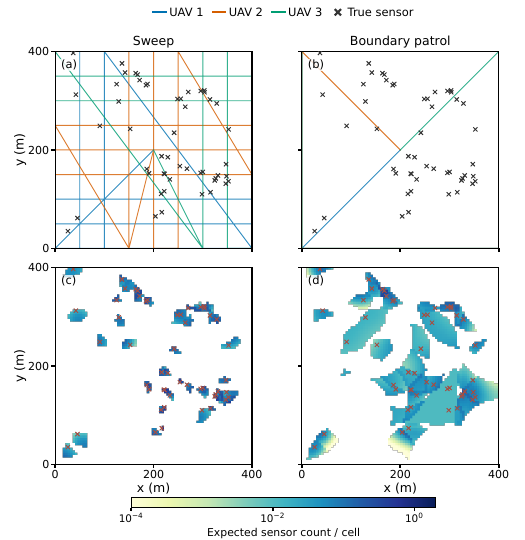}
\caption{RSSI survey routes (top) and corresponding estimated sensor distributions (bottom) for sweep (left) and boundary patrol (right). Crosses indicate true sensor positions; colors indicate the expected sensor count per cell.}
\vspace{-8pt}
\label{fig:rssi_localization}
\end{figure}

As shown in Fig.~\ref{fig:rssi_localization}, the adopted
sweep achieves a mean localization error of $4.15$~m using posterior-mean estimates across
three sensor distributions with two RSSI noise realizations
each, compared with $14.65$~m for boundary patrol.
The retained credible regions contain all true sensor positions in the evaluated cases, providing sufficiently accurate location estimates for subsequent policy training.
Optimizing survey trajectories, which may reduce survey cost while maintaining localization quality, is beyond the scope of this work.

\subsection{Data-Collection Performance}

\begin{figure}[!t]
\centering
\includegraphics[width=\columnwidth]{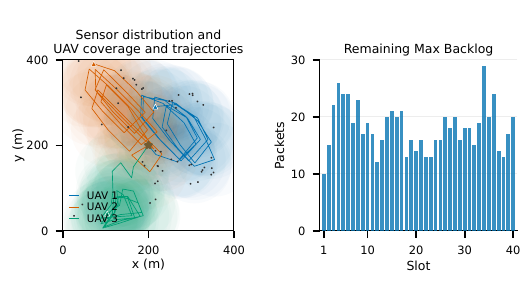}
\vspace{-15pt}
\caption{UAV trajectories and remaining maximum sensor backlog over 40 collection slots of RISE-DAC trained using RSSI-estimated sensor regions. Translucent disks indicate UAV coverage at collection positions.}
\label{fig:trajectory_backlog}
\end{figure}

\begin{figure}[!t]
\centering
\includegraphics[width=\columnwidth]{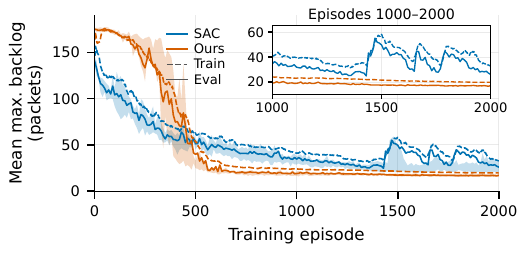}
\vspace{-8pt}
\caption{Training and evaluation max. backlog of SAC and RISE-DAC averaged over eight sensor distributions. Dashed and solid curves represent training and evaluation, respectively. Shaded bands indicate the interquartile range of evaluation backlog across distributions. The inset enlarges last 1000 episode.}
\vspace{-8pt}
\label{fig:learning_backlog}

\end{figure}

We compare the proposed RISE-DAC with SAC under the same simulation environment.
Policies are trained using the estimated sensor regions and evaluated using the true sensor positions.
Each policy is trained for 2000 episodes, with 100 decision slots per episode.
Evaluation is performed every 10 episodes using 10 packet-arrival realizations.
Fig.~\ref{fig:trajectory_backlog} illustrates the trajectories and backlog evolution over 40 collection slots for a RISE-DAC policy.
It is shown that UAVs serve different parts of the region to increase the collection efficiency. The maximum backlog is kept from monotonic increasing, indicating all sensors are revisited regularly.

Final performance is averaged over the last 200 training episodes and the evaluation checkpoints within this interval.
Fig.~\ref{fig:learning_backlog} compares the training and evaluation curves, averaged equally across the eight sensor distributions.
RISE-DAC achieves lower average maximum backlog and exhibits smaller fluctuations in later training stage, outperforming SAC across all eight sensor distributions (Table~\ref{tab:rssi_train_eval}).
The average training backlog decreases from $40.76$ to $19.92$ packets, while the average evaluation backlog decreases from $33.59$ to $16.96$ packets, corresponding to a $49.5\%$ reduction.
Both methods achieve lower backlog during evaluation, consistent with the conservative training coverage condition in \eqref{eq:credible_region_coverage}.

To examine the effect of localization uncertainty, we compare policies trained using true sensor positions and RSSI-estimated regions on four sensor distributions under both algorithms. 
As shown in Table~\ref{tab:rssi_train_eval}, for SAC, the average evaluation backlog increases from $22.80$ to $45.78$ packets when RSSI-estimated regions are used for training, whereas that of RISE-DAC only increases from $15.86$ to $17.50$ packets.
The much smaller performance degradation suggests that RISE-DAC is less sensitive to localization uncertainty in the experiments.

\begin{table}[!t]
\caption{Mean maximum backlog (packets) over the last 200 training episodes across eight sensor distributions.}
\vspace{-6pt}
\label{tab:rssi_train_eval}
\centering
\footnotesize
\setlength{\tabcolsep}{3pt}
\renewcommand{\arraystretch}{1.12}
\begin{tabular*}{\columnwidth}{@{\extracolsep{\fill}}crrrrr@{}}
\toprule
& \multicolumn{2}{c}{Training} & \multicolumn{2}{c}{Evaluation} & \\
\cmidrule(lr){2-3}\cmidrule(lr){4-5}
Sensor Distribution & SAC & RISE-DAC & SAC & RISE-DAC & Gain (\%) \\
\midrule
1 & 44.85 & \textbf{23.08} & 29.82 & \textbf{18.45} & 38.1 \\
2 & 25.37 & \textbf{17.34} & 19.52 & \textbf{14.74} & 24.5 \\
3 & 106.88 & \textbf{21.68} & 93.57 & \textbf{17.84} & 80.9 \\
4 & 22.27 & \textbf{17.44} & 16.69 & \textbf{14.50} & 13.1 \\
5 & 42.96 & \textbf{21.23} & 40.20 & \textbf{18.96} & 52.8 \\
6 & 27.74 & \textbf{17.91} & 22.54 & \textbf{15.90} & 29.5 \\
7 & 26.12 & \textbf{21.91} & 21.29 & \textbf{19.03} & 10.7 \\
8 & 29.87 & \textbf{18.78} & 25.10 & \textbf{16.27} & 35.2 \\
\midrule
Mean & 40.76 & \textbf{19.92} & 33.59 & \textbf{16.96} & 49.5 \\
\midrule
True (mean) & 23.15 & \textbf{15.95} & 22.80 & \textbf{15.86} & 30.5\\ 
Estimate (mean) & 55.02 & \textbf{20.83} & 45.78 & \textbf{17.50} & 61.8\\ 
\bottomrule
\end{tabular*}
\par\vspace{2pt}
\begin{minipage}{\columnwidth}
\scriptsize
Lower backlog is better. Gain denotes the reduction in evaluation backlog relative to SAC. Training uses RSSI-estimated regions; evaluation uses true positions.
\vspace{-6pt}
\end{minipage}
\end{table}

\section{Conclusion}
\label{sec:conclusion}

In this paper, we have studied persistent multi-UAV data collection with unknown sensor locations and stochastic packet arrivals.
We have proposed RISE-DAC, which has integrated RSSI-based probabilistic sensor localization with a conditional diffusion actor--critic for coordinated UAV trajectory control.
Simulation results have shown that compared to the SAC benchmark, RISE-DAC has achieved more stable convergence, lower average maximum sensor backlog, and much stronger resistance to the sensor uncertainties.

\bibliographystyle{IEEEtran}
\bibliography{References}
\end{document}